\documentclass[%
reprint,
superscriptaddress,
footinbib,
 amsmath,amssymb,
 aps,% physrev,
prx
]{revtex4-2}

\usepackage{graphicx}% Include figure files
\usepackage{dcolumn}% Align table columns on decimal point
\usepackage{bm}% bold math
\usepackage{dcolumn}  % Align on decimal point if needed
\usepackage{multirow}
\usepackage{makecell} % For M{...} column type in tables
\usepackage{amsmath}
\usepackage{tikz}
\usepackage{booktabs}        % \toprule, \midrule, \cmidrule, \bottomrule
\usepackage{threeparttable}  % threeparttable, tablenotes, \tnote
\usepackage{xcolor}

\usepackage{cancel,dsfont}
\usepackage[separate-uncertainty=true,range-phrase=--,multi-part-units=single,range-units=single]{siunitx}
\newcommand{\avg}[1]{\langle#1\rangle}
\newcommand{\avgss}[1]{\langle#1\rangle_{\infty}}
\newcommand{\kB}{k_{\text{B}}}
\newcommand{\tra}[2][]{{#2}^{\operatorname{#1{T}}}}
\DeclareMathOperator{\tr}{tr}
\DeclareMathOperator{\diag}{diag}
\newcommand{\bp}[1]{\left(#1\right)}

\usepackage{hyperref}% add hypertext capabilities
\hypersetup{
    colorlinks,
    linkcolor={blue},
    citecolor={blue},
    urlcolor={blue}
}

\usepackage[capitalize]{cleveref}
\crefname{appendix}{Appendix}{Appendices}
\Crefname{appendix}{Appendix}{Appendices}
\Crefname{section}{Sec.}{Secs.}
\Crefname{equation}{Eq.}{Eqs.}
\creflabelformat{equation}{(#2#1#3)}
\crefrangelabelformat{equation}{#3(#1)#4--#5(#2)#6}
\crefrangelabelformat{section}{#3#1#4--#5#2#6}
\crefrangelabelformat{subsection}{#3#1#4--#5#2#6}
\crefrangelabelformat{figure}{#3#1#4--#5#2#6}
\crefrangelabelformat{table}{#3#1#4--#5#2#6}

\makeatletter
\AddToHook{env/ruledtabular/before}{%
  \def\colrule{%
    \noalign{\vskip 2pt}%
    \hline
    \noalign{\vskip 2pt}%
  }%
  \def\array@row@pre@float{%
    \hline\hline
    \noalign{\vskip 2pt}%
  }%
  \def\array@row@pst@float{%
    \noalign{\vskip 2pt}%
    \hline\hline
  }%
}
\makeatother

\usepackage{orcidlink}
\usepackage{etoolbox}
\makeatletter
\patchcmd{\paragraph}{-1em}{-.0001em}{}{ }
\patchcmd{\subparagraph}{-1em}{-.0001em}{}{ }
\makeatother
\begin{document}

\preprint{APS/123-QED}

\title{Brownian gyrator recapitulates thermodynamic operating modes of sensory hair cells}

% \collaboration{CLEO Collaboration}%\noaffiliation
\author{Yanathip Thipmaungprom \orcidlink{0009-0004-4197-313X}}
    \affiliation{Cell Biology, Neurobiology and Biophysics, Department of Biology, Faculty of Science, Utrecht University, Utrecht, the Netherlands}
    \affiliation{Center for Complex Systems Studies, Utrecht University, Utrecht, The Netherlands}
\author{Roman Belousov \orcidlink{0000-0002-8896-8109}}
    \email{roman.belousov@embl.de}
    \affiliation{EMBL---European Molecular Biology Laboratory, Heidelberg 69117, Germany}
\author{Florian Berger \orcidlink{0000-0003-3355-4336}}
    \email{f.m.berger@uu.nl}
    \affiliation{Cell Biology, Neurobiology and Biophysics, Department of Biology, Faculty of Science, Utrecht University, Utrecht, the Netherlands}
    \affiliation{Center for Complex Systems Studies, Utrecht University, Utrecht, The Netherlands}

\date{\today}% It is always \today, today,
             %  but any date may be explicitly specified

\begin{abstract}
Biological sensory systems, such as vertebrate hair cells, use sophisticated machinery to achieve high sensitivity and signal amplification through energy transduction. To explore the energetic principles underlying these functions, we introduce a modified driven Brownian gyrator: two interacting particles held at different temperatures in an asymmetric harmonic potential are subject to a linear feedback force and external periodic driving. Using stochastic thermodynamics, we derive exact analytical expressions for the steady-state heat and power flows. Their signs yield seven distinct thermodynamic regimes. Just two dimensionless numbers, the feedback coupling and the temperature ratio, control these regimes and divide them into five classes. Within each class, the gyrator can switch between two such regimes in response to changes in the external driving. In principle, the feedback-driven gyrator reproduces all four thermodynamic operating modes previously identified in a nonlinear oscillator model of hair-cell bundles---direct and reverse work-to-work transduction, heating, and an effective refrigerator. This nonlinear model, however, unlike the Brownian gyrator, allows the external signal to interact with multiple operating modes while the internal system parameters remain fixed.
\end{abstract}

%\keywords{Suggested keywords}%Use showkeys class option if keyword
                              %display desired
\maketitle

%\tableofcontents

%%%
\section{\label{sec:intro}Introduction}
The Brownian gyrator is a paradigmatic stochastic model of oscillatory motion in a general harmonic potential sustained by two heat baths at different temperatures~\cite{filliger2007}. Due to its simplicity, this model has been systematically studied as a principal scheme for microscopic heat engines~\cite{proesmans2016,lee2020,filliger2007,lin2022,bae2021,dotsenko2013,chang2021,Cerasoli2022,adersh2025}, also in more general settings~\cite{Nascimento2021,squarcini2022,Abdoli2022,Leighton2024,Muhsin2025,Cerasoli2018,Herbeau2026,Majumdar2026}. Such engines can be constructed using either a single or a pair of Brownian particles~\cite{park2016,proesmans2016,lee2020,bae2021,mamede2022,lin2022}. Existing publications primarily address questions of optimal thermodynamic efficiency, power output, or both under various driving conditions~\cite{park2016,proesmans2016,lee2020,mamede2022,Abdoli2025}.

Thermodynamic principles of energy conversion at microscopic scales also play an important role in biological systems, such as the molecular motors F\textsubscript{1}-ATPase~\cite{toyabe2011} and kinesin~\cite{liepelt2009}, and, more recently, sensory hair cells~\cite{thipmaungprom2026}. However, biological systems do not necessarily operate at the highest efficiency, which they must sometimes balance with the ability to adapt their response to varying stimuli. For instance, kinesin motors adjust their operational mode in response to the load force~\cite{liepelt2009}. Sensory hair cells, another example, can amplify weak mechanical signals while avoiding interactions with the strong stimuli to prevent damage~\cite{oxenham2003}.

\begin{figure}[t!]%[tbhp]
\centering
\includegraphics[width=\columnwidth]{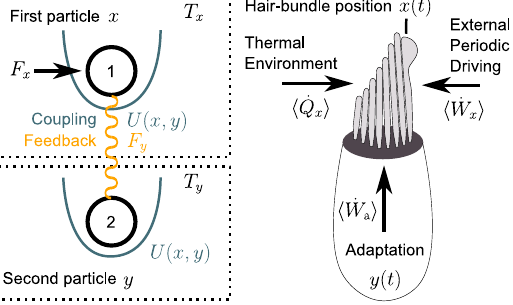}
\caption{Left: Schematic of two interacting particles coupled by the potential $U(x,y)$. Each particle experiences thermal fluctuations at a temperature $T_i$ ($i=x,y$). The first particle is driven by an external time-dependent force $F_x(t)$, whereas the second is subject to a feedback force $F_y(x,y)$. Right: Schematic of a hair cell with its hair bundle on top. In this cell, energy is exchanged between the cell's thermal environment, the hair bundle characterized by the position $x(t)$ of its tallest cilium (the kinocilium), and two agents: an internal active adaptation described by the hidden variable $y(t)$ and an external periodic driving with a certain amplitude and frequency. The average rates of energy exchange between the hair bundle and these three agents represent flows in the system: heat $\avg{\dot{Q}_x}$ exchanged with the environment, active power $\avg{\dot{W}_{\rm a}}$ applied by the internal adaptation, and external power $\avg{\dot{W}_x}$ supplied by the periodic driving. Black arrows indicate the positive sense of individual energy flows.}
\label{fig:intro}
\end{figure}

Motivated by the thermodynamic scheme of oscillating hair-cell bundles in auditory sensory cells~\cite{thipmaungprom2026}, we introduce linear feedback and external periodic driving into the original Brownian gyrator model (\cref{fig:intro}). We then study the modified system's ability to switch between thermodynamic regimes in response to variations in its control parameters or external driving. We derive closed-form expressions for steady-state energy flows, in the form of heat and power, and use them to characterize the operating modes of the modified Brownian gyrator driven by a periodic force at different frequencies and amplitudes.

The thermodynamic regimes of the modified Brownian gyrator are determined by the signs of the steady-state energy flows and the temperature difference between the two heat baths. To identify distinct sign configurations of heat and power exchange, we classify the system’s behavior in terms of two parameters: the feedback coupling and the temperature ratio. Within each of the five classes we thus define, the gyrator can transition between just two specific thermodynamic regimes, depending on the driving frequency and amplitude, while the other regimes remain inaccessible. By inspecting all possible transitions, we establish the complete set of viable sign configurations of the energy flows.
 
The modified Brownian gyrator reproduces all four thermodynamic operating modes identified previously in a nonlinear oscillatory model of hair-cell bundles~\cite{thipmaungprom2026}. Thus, our linear model recapitulates the ability of biological systems to change their functional states and to engage different modes of energy conversion, highlighting how nonlinear interactions improve these capabilities. At the same time, our theory illustrates the potential of Brownian engines to reproduce functional elements of microscopic signal sensors and amplifiers.

%%%
\section{\label{sec:second}Model}
The Brownian gyrator is usually presented as two interacting one-dimensional particles with coordinates $x$ and $y$ in a harmonic potential
\begin{equation}\label{eq:U}
U(x,y) = \frac{K_x}{2}x^2+\frac{K_y}{2}y^2+\rho \sqrt{K_x K_y}xy
\end{equation}
with a dimensionless coupling $0 < |\rho| < 1$ and stiffness constants $K_x$ and $K_y$. Without loss of generality, we focus on a strictly positive $\rho > 0$: our results are applicable to the case of $\rho' = - \rho < 0$ upon substitution $x = -x'$, which leaves the form of the potential $U(x', y)$ invariant.

Each particle, separately, is in contact with its own heat reservoir at the respective temperatures $T_x$ and $T_y$. In the overdamped limit, we model the dynamics of the system by Langevin equations
\begin{align}
\label{eq:xg}
\gamma_x \dot{x} &= -\partial_{x} U(x,y) + F_x + \sqrt{2k_{\rm B}T_x\gamma_x}\eta_x, \\
\label{eq:yg}
\gamma_y \dot{y} &= -\partial_{y} U(x,y) + F_y + \sqrt{2k_{\rm B}T_y\gamma_y}\eta_y,
\end{align}
in which $\gamma_i$ ($i=x,y$) is a friction coefficient, $F_x(t)$ is an external time-dependent force, $F_y(x, y)$ is a feedback force, and $k_{\rm B}$ is the Boltzmann constant (Fig.~\ref{fig:intro}). The independent Gaussian white-noise terms $\eta_i$ have zero mean and are delta-correlated in time, i.e.\ $\avg{\eta_i(t)}=0$ and $\avg{\eta_i(t)\eta_j(t')}=\delta_{ij}\delta(t-t')$. In our model, we introduce an external \textit{signal} and the feedback force of the form
\begin{align}
\label{eq:Fx}
F_x &= A_x\sin(\omega_x t+\phi_x), \\
\label{eq:Ff}
F_y &= B_x x + B_y y,
\end{align}
whose parameters $A_x$, $B_i$, $\omega_x$, and $\phi_x$ are summarized in Table~\ref{tab:params_ori}. Note that $F_y$ is an autonomous function of the system's state rather than a measurement-based control protocol.

\begin{table}[htb]
    \caption{Summary of physical-model parameters.}
    \label{tab:params_ori}
    \begin{ruledtabular}
    \begin{tabular}{l l l}
        Parameter (unit) & Definition & Domain \\ \colrule
        $K_x$, $K_y$ (\si{N\cdot {m}^{-1}}) & Stiffness & $(0,\infty)$ \\
        $\rho$ & Coupling coefficient & $(0,1)$ \\
        $B_x$, $B_y$ (\si{N\cdot {m}^{-1}}) & Feedback parameters & $(-\infty,\infty)$ \\
        $\gamma_x$, $\gamma_y$ (\si{N\cdot s\cdot {m}^{-1}}) & Friction coefficients & $(0,\infty)$ \\
        $T_x$, $T_y$ (\si{K}) & Heat baths' temperatures & $(0,\infty)$ \\
        $A_x$ (\si{N}) & Driving amplitude & $[0,\infty)$ \\
        $\omega_x$ (\si{{\rm rad} \cdot s^{-1}}) & Angular driving frequency & $(0,\infty)$ \\
        $\phi_x$ (\si{rad}) & Initial phase of the driving & $[0, 2\pi)$
    \end{tabular}
    \end{ruledtabular}
\end{table}

Following the formalism of Sekimoto \cite{sekimoto1998langevin}, we count every energy flow as positive when it enters the system. Accordingly, $\dot{Q}_x$ and $\dot{Q}_y$ denote the rates at which the first and second particles absorb heat from their reservoirs at temperatures $T_x$ and $T_y$, while $\dot{W}_x$ and $\dot{W}_y$ denote the power delivered by the external driving to the first particle and by the feedback force to the second particle, in the time interval $[t,t+dt]$ as
\begin{align}\label{eq:dQx}
    \dot{Q}_x &\equiv (- \gamma_x \dot{x} + \sqrt{2 k_{\rm B}T_x \gamma_x} \eta_x) \circ \dot{x} \nonumber \\ 
    &= \left[\partial_x U(x,y) - F_x \right] \circ \dot{x}, \\
    \label{eq:dQy}
    \dot{Q}_y &\equiv (- \gamma_y \dot{y} + \sqrt{2 k_{\rm B}T_y \gamma_y} \eta_y) \circ \dot{y} \nonumber \\ 
    &= \left[\partial_y U(x,y) - F_y \right] \circ \dot{y}, \\
    \label{eq:dWx}
    \dot{W}_x &\equiv  A_x \sin(\omega_x t + \phi_x) \circ \dot{x}, \\
    \label{eq:dWy}
    \dot{W}_y &\equiv [B_x x + B_y y] \circ \dot{y},
\end{align}
in which we interpret $\circ$ as the Stratonovich multiplication.
The defining \crefrange{eq:dQx}{eq:dWy} ensure that the sum
\begin{equation}\label{eq:law1}
    \dot{Q}_x + \dot{Q}_y + \dot{W}_x + \dot{W}_y = \partial_x U(x,y) \circ \dot{x} + \partial_y U(x,y) \circ \dot{y}=\dot{U}
\end{equation}
yields the total change of internal energy and thereby fulfills the first law of stochastic thermodynamics at the single-trajectory level over the time interval $[t, t + dt]$ \cite{sekimoto1998langevin}.

To characterize the steady-state behavior of the system, we determine the time average of a thermodynamic flow $\dot{\mathcal O}$ as
\begin{equation}\label{eq:avg}
    \avg{\dot{\mathcal{O}}} \equiv \lim_{t \to \infty} \frac{1}{t}\int_0^t d\mathcal{O}.
\end{equation}
The system's thermodynamic regimes are thus determined by the heat flows $\avg{\dot{Q}_i}$, the supplied power $\avg{\dot{W}_i}$, and the temperature difference between the heat reservoirs. Because the steady-state average of the internal energy $\avg{U}$ is constant, \cref{eq:law1} implies
\begin{equation}\label{eq:avgdU}
    \avg{\dot{U}} = \avg{\dot{Q}_x} + \avg{\dot{Q}_y} + \avg{\dot{W}_x} + \avg{\dot{W}_y}= 0,
\end{equation}
which always allows us to determine each average flow from the other three.

The steady state imposes further constraints on the parameters of our model. Its stability requires that the system matrix (\cref{app:matrix})
\begin{equation}\label{eq:sys_mtx}
    \bm M = \begin{pmatrix} M_{xx} & M_{xy} \\ M_{yx} & M_{yy} \end{pmatrix} = \begin{pmatrix}
        \frac{K_x}{\gamma_x} & \frac{\rho\sqrt{K_x K_y}}{\gamma_x} \\
        \frac{\rho\sqrt{K_x K_y} - B_x}{\gamma_y} & \frac{K_y - B_y}{\gamma_y}
    \end{pmatrix}
\end{equation}
has eigenvalues with positive real parts. This condition implies that its trace and determinant must satisfy
\begin{equation}\label{eq:stability}
    \lambda = \tr \bm M > 0,\qquad \omega_0^2 = \det \bm M> 0.
\end{equation}
In particular, together with \cref{tab:params_ori}, the above results imply
\begin{equation}
    \frac{B_y}{K_y} < \frac{\gamma_y K_x}{\gamma_x K_y} + 1,
    \qquad
    \frac{\rho B_x}{\sqrt{K_x K_y}} > \frac{B_y}{K_y} + \rho^2 - 1.
\end{equation}

%%%
\section{\label{sec:third}Thermodynamic regimes}
To analyze the thermodynamic regimes of our model, we introduce the dimensionless parameters of the feedback coupling $b$, the temperature ratio $\Theta$, and the friction asymmetry $r$:
\begin{equation}\label{eq:bthetar}
    b = \frac{B_x}{\rho \sqrt{K_x K_y}},\qquad
    \Theta = \frac{T_y}{T_x},\qquad
    r = \gamma_y / \gamma_x
\end{equation}
To factor out the scaling freedom associated with the system's dynamic similarity, we adopt units of length $\ell$, time $\mathcal T$, and energy $\varepsilon$ fixed by
\begin{equation}\label{eq:units}
\ell = \sqrt{\frac{\kB T_x}{K_x}},
\qquad \mathcal{T} = \frac{\gamma_x}{K_x},
\qquad \varepsilon = \kB T_x.
\end{equation}
With this choice, the constants $\gamma_x$ and $K_x$ become convenient units of friction and stiffness, respectively.

\begin{figure}[t]
\centering

\includegraphics[width=\columnwidth]{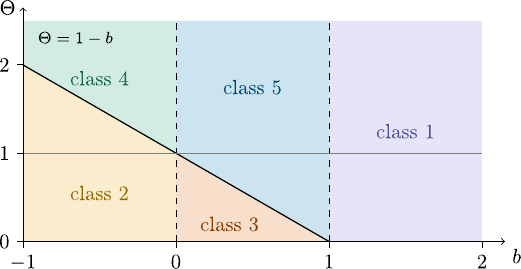}
\caption{Thermodynamic behavior of the modified driven Brownian gyrator is organized into five classes defined in the parameter space $(b,\Theta)$ [\cref{eq:bthetar}]. These classes occupy color-coded regions outlined by critical values $b=0$, $b=1$, and $\Theta = 1 - b$ of the coefficients in \crefrange{eq:Qx}{eq:Wy}. The cold-colored regions above the line $\Theta=1-b$ always correspond to negative energy flow $\avg{\dot Q_x}$. The classes to the left of the value $b=1$ are described by the positive power $\avg{\dot W_x}$. Importantly, each class includes at most one nontrivial transition between the thermodynamic regimes from \cref{tab:regimes} triggered by the signal parameters $(\omega_x, A_x)$.}
\label{fig:classes}
\end{figure}

Since the Brownian gyrator represents a linear dynamical system, we can obtain its closed-form steady-state solutions and expressions for the average energy flows (\cref{app:solution,app:energetics}):

\begin{align}
    \label{eq:Qx}
    \avg{\dot Q_x} =& - \frac{A_x^2 \omega_x^2 (M_{yy}^2 + \omega_x^2)}{2 \gamma_x \Upsilon} + \frac{\varepsilon M_{xy}^2 (1-b-\Theta)}{r\lambda},
    \\\label{eq:Qy}
    \avg{\dot Q_y} =& -\frac{r A_x^2 \omega_x^2 M_{yx}^2}{2 \gamma_x \Upsilon} - \frac{\varepsilon M_{xy}^2 (1-b)(1-b-\Theta)}{r \lambda},
    \\\label{eq:Wx}
    \avg{\dot W_x} =& \frac{A_x^2 \omega_x^2}{2 \gamma_x \Upsilon}\Big(\omega_x^2 + M_{yy}^2 + r^{-1} (1-b) M_{xy}^2 \Big),
    \\\label{eq:Wy}
    \avg{\dot W_y} =& -\frac{A_x^2 \omega_x^2 M_{xy}^2 b (1 - b)}{2 r \gamma_x \Upsilon} - \frac{\varepsilon M_{xy}^2 b (1 - b - \Theta)}{r \lambda},
\end{align}
in which
$$
    \Upsilon = (\omega_x^2-\omega_0^2)^2+\lambda^2 \omega_x^2 > 0.
$$
From these technical mathematical results, we obtain a complete list of admissible thermodynamic regimes summarized in \cref{tab:regimes}, which we further organize into five different classes (\cref{fig:classes}) as follows.

\begin{table}[htb]
    \caption{Thermodynamic regimes of the modified Brownian gyrator determined by the sign configurations of the energy flows: the heat absorption rates $\avg{\dot Q_{i=x,y}}$ and supplied power $\avg{\dot W_{i=x,y}}$. All flows are positive when energy enters the system. Only two nontrivial regimes occur in each class of thermodynamic behavior defined in \cref{fig:classes}.}
    \label{tab:regimes}
    \begin{ruledtabular}
    \begin{tabular}{lccccc}
        Regime & $\avg{\dot Q_x}$ & $\avg{\dot Q_y}$ & $\avg{\dot W_x}$ & $\avg{\dot W_y}$ & Classes \\ \colrule
        Heating & $<0$ & $<0$ & $>0$ & $>0$ &  1, 2, 4\\ 
        Transduction I & $<0$ & $<0$ & $<0$ & $>0$ &  1\\ 
        Transduction II & $<0$ & $<0$ & $>0$ & $<0$ & 3, 5\\ 
        Driven I & $<0$ & $>0$ & $>0$ & $>0$ & 5 \\
        Driven II & $>0$ & $<0$ & $>0$ & $>0$ & 2 \\
        Harvesting I & $<0$ & $>0$ & $>0$ & $<0$ & 4\\
        Harvesting II & $>0$ & $<0$ & $>0$ & $<0$ & 3\\
    \end{tabular}
    \end{ruledtabular}
\end{table}

Note that the sign of individual terms in \crefrange{eq:Qx}{eq:Wy} is entirely controlled by the coefficients $b$, $1-b$, and $1 - b - \Theta$, because all the other factors are strictly positive or nonnegative. Hence, the complete classification of the system's thermodynamic regimes can be developed in 
the space of just two dimensionless numbers $b$ and $\Theta$.

Specifically, the critical values $b = 0$, $1 - b = 0$, and $1 - b - \Theta = 0$ dissect the space $(b,\Theta)$ in five regions, that we define as \textit{classes} of the system's thermodynamic behavior (\cref{fig:classes}). Let us inspect each class by taking as its basic regime $(A_x, \omega_x) = 0$ and analyzing the energy flows \crefrange{eq:Qx}{eq:Wy} when $A_x > 0$ and $\omega_x > 0$. In the following, we call $(A_x,\omega_x)$ \textit{external parameters} of the signal, and the remaining parameters---\textit{internal}.

\begin{figure*}[t!]
\centering
\includegraphics[width=\textwidth]{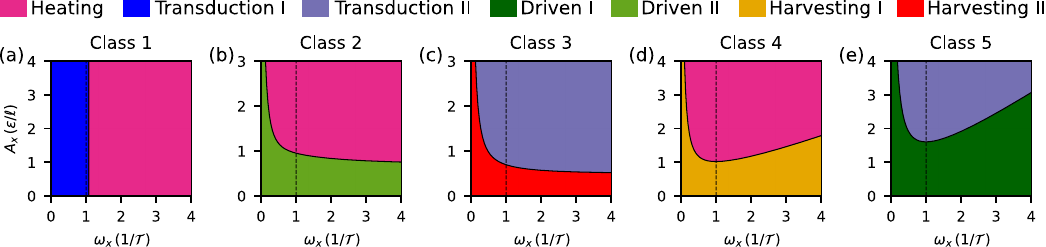}
\caption{Five classes of thermodynamic behavior (a)--(e): each class allows only one transition between two operating regimes (\cref{tab:regimes}). We use common values of model parameters, which are not fixed by the dynamic similarity \cref{eq:units}: $K_y = 0.5 K_x$, $\rho=0.85$, and $\gamma_y = \gamma_x$ ($r=1$). Specific parameter values in the examples: (a) $b = 6$, $\Theta = 1$, and $B_y = 1.3K_x$, (b) $b = -1.5$, $\Theta = 0.5$, and $B_y = -1.4K_x$, (c) $b = 0.167$, $\Theta = 0.05$, and $B_y = -0.8K_x$, (d) $b = -0.67$, $\Theta = 2$, and $B_y = -1.1K_x$, (e) $b = 0.167$, $\Theta = 1.3$, and $B_y = -0.8K_x$. The frequency of transition between power transduction I and heater in (a) is given by \cref{eq:class1}. Black lines in (b)--(e) indicate crossover lines (\cref{app:transitions}) described by \cref{eq:class23} in (b) and (c), and \cref{eq:class45} in (d) and (e), respectively. The vertical dashed lines indicate $\omega_x = \omega_0$.}
\label{fig:regimes_gyrator}
\end{figure*}

\paragraph*{Class 1: $b \ge 1 > 1 - \Theta$.}---Independently of the signal, both thermal baths absorb the heat $\avg{\dot Q_x} < 0$, $\avg{\dot Q_y} \le 0$, whereas the feedback power is positive: $\avg{\dot W_y} > 0$. The basic regime corresponds to a trivial heater $\avg{\dot W_y} > 0$ ($\avg{\dot W_x}=0$) sustained by the feedback force, and, if $b > 1 + r M_{yy}^2/M_{xy}^2$, see \cref{eq:bstar}, immediately turns into power transduction I with $\avg{\dot{W}_x}<0$ (Table II) when $A_x > 0$ at small frequencies $\omega_x$. This regime can be overridden by a signal of large frequency $\omega_x$ [\cref{app:transitions,eq:class1}], which restores the heater sign configuration of energy flows with $\avg{\dot W_x} > 0$ [\cref{fig:regimes_gyrator}(a)]. Besides the heater and power transduction I, no other sign configurations occur in this class of thermodynamic behavior.

\paragraph*{Class 2: $b \le 0$, $\Theta \le 1 - b$.}---Under these conditions the power terms $\avg{\dot W_x} \ge 0$ and $\avg{\dot W_y} \ge 0$ remain always nonnegative. In the basic thermodynamic regime, heat flows in the sense of $\avg{\dot Q_x} \ge 0$ and $\avg{\dot Q_y} \le 0$. Note that this class includes the generalized equilibrium at $\Theta = 1 - b$ and $A_x = 0$ when all energy fluxes through the system vanish simultaneously. A sufficiently strong signal is capable of flipping the sign of $\avg{\dot Q_x}$, thus converting the basic driven regime II into a heater [\cref{fig:regimes_gyrator}(b), \cref{app:transitions,eq:class23}]. The external driving cannot trigger other transitions of thermodynamic behavior in this class.

\paragraph*{Class 3: $0 < b \le 1 - \Theta$.}---Since $\Theta > 0$ is positive by definition~\cref{eq:bthetar}, this class implies $b < 1$. The basic thermodynamic regime then has the same signature of heat flow \cref{eq:Qx,eq:Qy} as in Class 2: $\avg{\dot Q_x} \ge 0$ and $\avg{\dot Q_y} \le 0$. The power flows \cref{eq:Wx,eq:Wy} remain nonnegative and nonpositive, respectively, regardless of the signal. This class allows a single sign change of the heat term $\avg{\dot Q_x}$, which becomes negative at sufficiently large $A_x$ and $\omega_x$ [\cref{app:transitions,eq:class23}], transforming the basic harvesting regime II into power transduction II [\cref{fig:regimes_gyrator}(c)].

\paragraph*{Class 4: $b < 0$, $\Theta > 1 - b$.}---These conditions always render a negative heat flow $\avg{\dot Q_x} < 0$ and a nonnegative power $\avg{\dot W_x} \ge 0$. We ignore here the case $b=0$ ($\avg{\dot W_y}=0$) associated with a trivial heat flow ($\avg{\dot W_x} = 0$) or power dissipation ($\avg{\dot W_x} > 0$). Therefore, the basic thermodynamic regime of this class corresponds to harvesting I as the feedback force extracts energy, $\avg{\dot W_y} < 0$, that flows into the system from the second bath, $\avg{\dot Q_y} > 0$. From \cref{eq:Qy,eq:Wy} one might expect that the external driving may trigger two sign changes yielding either a negative heat flow $\avg{\dot Q_y}$ or a positive power inlet $\avg{\dot W_y}$, or even both. Notably, the conditions for $A_x$ and $\omega_x$, that ensure $\avg{\dot Q_y} \le 0$ and $\avg{\dot W_y} \ge 0$ in Class 4, coincide [\cref{app:transitions,eq:class45}]. Consequently, the basic harvesting regime I can be converted into heating by a strong signal as both $\avg{\dot Q_y}$ and $\avg{\dot W_y}$ reverse their signs simultaneously ([\cref{fig:regimes_gyrator}(d)]).

\paragraph*{Class 5: $0 < b < 1$, $\Theta > 1 - b$.}---In the basic thermodynamic regime of this class, the heat flows between the heat baths, because $\avg{\dot Q_x} < 0$ and $\avg{\dot Q_y} > 0$, and the work of the feedback is positive, $\avg{\dot W_y} > 0$. The power $\avg{\dot W_x}$ supplied by the signal remains always positive. Again, from \cref{eq:Qy,eq:Wy} one might expect that the external driving may cause two sign changes, rendering either heat flow $\avg{\dot Q_y}$ or energy power $\avg{\dot W_y}$ negative. However, similarly to Class 4, the conditions for $A_x$ and $\omega_x$ that ensure $\avg{\dot Q_y} \le 0$ and $\avg{\dot W_y} \le 0$ coincide [\cref{app:transitions,eq:class45}]. Therefore, the only change of thermodynamic behavior the signal can produce is to convert the basic driven regime I into power transduction II ([\cref{fig:regimes_gyrator}(e)]).

The above analysis, organized by individual classes of thermodynamic behavior, exhausts all possible regimes of the modified Brownian gyrator (\cref{tab:regimes,fig:regimes_gyrator}). This analysis is greatly simplified by the mathematically established fact that each class allows only two such regimes (\cref{app:transitions}).

Of the sixteen combinatorially possible sign configurations of the energy flows, only seven are thermodynamically admissible within our model (\cref{tab:regimes}). The heater, encountered in Classes 1, 2, and 4, represents dissipation of the power supplied by the driving and feedback forces into the two baths. The power transduction I and II channels the energy from the feedback to the signal and from the signal to the feedback, respectively, while a fraction of this energy is dissipated into the two heat reservoirs. The driven regimes I and II describe heat flow from bath $y$ to $x$ and from $x$ to $y$, respectively, which can be supplemented or sustained by energy inflow from the feedback and the external force. The harvesting regime enables the feedback to draw energy from the heat flow between the two baths, enhanced or upheld by the signal power. \cref{app:regimes} inspects further variations of thermodynamic details within the regimes of the modified Brownian gyrator.

%%%
\section{\label{sec:fourth}Thermodynamic operating modes of sensory hair cells}
Since our modifications of the Brownian gyrator are inspired by a nonlinear model of hair-bundle oscillations, it is instructive to qualitatively compare the thermodynamic behavior of the two systems. In the hidden Van der Pol -- Duffing model of hair bundle~\cite{thipmaungprom2026}, the variable $y$ is treated as a controlled parameter evolving according to the stochastic protocol described by \cref{eq:yg}, as discussed below. This interpretation is convenient when the hidden variable $y$ is not accessible in experiments, and the individual energy flows $\dot Q_y$ and $\dot W_y$ cannot be resolved.

The hair bundles studied in Ref.~\cite{thipmaungprom2026} are mechanosensory organelles of sensory hair cells (\cref{fig:intro}) found in the bullfrog sacculus and in the sensory organs of other vertebrates~\cite{Martin2003,reichenbach_2014,hudspeth_2014,hudspeth2024}. As in the Brownian gyrator, the dynamics of a hair bundle can be described by two degrees of freedom $(x,y)$, where $x$ denotes the position of the bundle tip and $y$ effectively represents the state of an internal cellular process. The periodic driving force $F_x(t)$ corresponds to external mechanical stimulation, whereas the feedback force $F_y$ arises from the active adaptation mechanism. The first heat bath represents the fluid surrounding the hair bundle at temperature $T_x$, whereas the effective temperature $T_y$ accounts for intrinsic noise arising from the internal adaptation machinery, involving myosin motor activity, ion-channel gating, and ATP hydrolysis. Accordingly, the temperature ratio $\Theta$ defined in Eq.~\eqref{eq:bthetar} characterizes the level of active fluctuations associated with the adaptation process rather than an actual thermal gradient between two heat reservoirs.

Adopting the above interpretation of the system thermodynamics to the modified Brownian gyrator, we do not treat $\dot Q_y$ and $\dot W_y$ separately. Instead, we define the stochastic power supplied by the active process $\dot W_{\rm a} = \dot Q_y + \dot W_y$,
whose steady-state average yields
\begin{equation}\label{eq:Wa}
    \avg{\dot W_{\rm a}} = -\frac{A_x^2 \omega_x^2 M_{xy}^2(1-b)}{2 r\gamma_x \Upsilon} - \frac{\varepsilon M_{xy}^2(1-b-\Theta)}{r \lambda}.
\end{equation}
This definition of the active power and energy flows given by \cref{eq:Qx,eq:Wx} is fully consistent with the thermodynamics of the hidden Van der Pol -- Duffing model in Ref.~\cite{thipmaungprom2026}.

To identify the thermodynamic \textit{operating modes} in the above interpretation of the modified Brownian gyrator (\cref{tab:regimes_hb}), we employ the method of the previous section. Replacing \cref{eq:Qy,eq:Wy} with \cref{eq:Wa}, we inspect Classes 1--5 of thermodynamic behavior defined in the parameter space $(b, \Theta)$.

\begin{table}[htb]
    \caption{Operating modes of the modified Brownian gyrator in terms of energy flows $\avg{\dot Q_x}$, $\avg{\dot W_x}$, and $\avg{\dot W_{\rm a}}$ and their occurrence in the classes of thermodynamic behavior (\cref{fig:classes}).}
    \label{tab:regimes_hb}
    \begin{ruledtabular}
    \begin{tabular}{lcccc}
        Operating mode  & $\avg{\dot Q_x}$ & $\avg{\dot W_x}$ & $\avg{\dot W_{\rm a}}$ & Classes \\ \colrule
        Heater & $<0$ & $>0$ & $>0$ & 1, 4, 5\\
        Direct work-to-work transducer & $<0$ & $>0$ & $<0$ & 2--5\\
        Reverse work-to-work transducer & $<0$ & $<0$ & $>0$ & 1\\
        Effective refrigerator & $>0$ & $>0$ & $<0$ & 2, 3
    \end{tabular}
    \end{ruledtabular}
\end{table}

\begin{figure}[t!]
\centering
\includegraphics[width=\columnwidth]{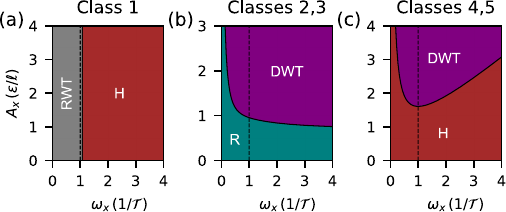}
\caption{Changes between operating modes of the Brownian gyrator in Classes 1--5 of thermodynamic behavior: direct (DWT, purple) and reverse (RWT, gray) work-to-work transducers, heater (H, brown), and effective refrigerator (R, teal). The results in panels (a), (b), and (c) correspond to the same sets of parameter values as used in Fig.~\ref{fig:regimes_gyrator}(a), (b), and (e), respectively. The vertical dashed line indicates $\omega_x=\omega_0$. The frequency of transition between RWT and heater in (a) is given by \cref{eq:class1}. The black lines in (b) and (c) indicate the crossover lines (\cref{app:transitions}) described by \cref{eq:class23,eq:class45}, respectively.}
\label{fig:modes}
\end{figure}

The basic trivial heater of Class 1, $\avg{\dot Q_x} < 0$ and $\avg{\dot W_{\rm a}} > 0$, turns into a reverse work-to-work transducer (RWT) with $\avg{\dot W_x} < 0$ in presence of a signal with low frequencies if $b > 1 + r M_{yy}^2/M_{xy}^2$ [\cref{fig:modes}(a)]. High frequencies restore the heating mode with positive $\avg{\dot W_x}$. Classes 2 and 3 share one pair of operating modes, as both terms in \cref{eq:Wa} are nonpositive, and thus $\avg{\dot W_{\rm a}}<0$ remains always negative. A weak signal yields an effective refrigerator with positive $\avg{\dot Q_x}$ and $\avg{\dot W_x}$, which a strong signal overrides, producing a direct work-to-work transducer (DWT) with a negative $\avg{\dot Q_x}$ [\cref{fig:modes}(b)]. The critical curve is the same as for the corresponding change of thermodynamic regime [\cref{eq:class23}]. Classes 4 and 5 allow the signal to switch between the same operating modes of the heater with positive $\avg{\dot W_{\rm a}}$ and DWT with negative $\avg{\dot W_{\rm a}}$ [\cref{fig:modes}(c), \cref{app:transitions,eq:class45}].

The above analysis establishes that the nonlinear model of hair-bundle oscillation from Ref.~\cite{thipmaungprom2026} and our modified Brownian gyrator share the same set of thermodynamic operating modes. In the latter model, when all the internal parameters are fixed, the external signal may only interact with at most two such modes. However, the hidden Van-der-Pol -- Duffing oscillator of Ref.~\cite{thipmaungprom2026} enables some combinations of parameters to engage all operating modes in response to external periodic driving of specific amplitudes and frequencies.

In Ref.~\cite{thipmaungprom2026} the operating modes of the hair bundle have been attributed to its function of signal amplification and detection. RWT can amplify signals of low frequencies. However, unlike the modified Brownian gyrator, the nonlinear model confines this effect not only to low frequencies but also to amplitudes below an upper bound. The change between the heater and DWT can be related to the detection of signals whose amplitude exceeds the transition threshold. The system is particularly responsive to a periodic driving at the natural frequency of the oscillator $\omega_0$---a property reproduced by the Brownian gyrator [\cref{fig:modes}(c)].

%%%
\section{Discussion}

As a paradigmatic model of a heat engine, the Brownian gyrator can serve as a building block for microscopic devices. We have embedded its original scheme in a framework inspired by the biological functions of hair-cell bundles, introducing interactions with an external signal and a feedback force. The resulting system recapitulates all the operating modes identified in a nonlinear model of hair-bundle motion. By deriving exact analytical expressions for thermodynamic flows, we have analyzed the energetics of these modes.

The modes of direct and reverse work-to-work transduction have been associated with the functions of hair-cell bundles in signal sensing and amplification~\cite{thipmaungprom2026}. The modified Brownian gyrator thus provides insights into potential design elements for microscopic devices with similar functionalities and highlights the advantages of nonlinear schemes.

In particular, distinct ranges of internal parameters are necessary to implement in the modified Brownian gyrator all the operating modes that the hidden Van der Pol -- Duffing model exhibits with individual combinations of parameter values. The key ingredients that enable these modes in our scheme are the parameter $b$ controlling the coupling between the coordinate $x$ and the feedback force, and the ratio of temperatures $\Theta$ of the two heat baths.

Our linear model also fails to capture the upper amplitude threshold for reverse work transduction observed in the hidden Van der Pol–Duffing model. This result suggests that the nonlinear response to external driving may be essential in a mechanism that protects the hair bundles against excessive mechanical loads.

Our results indicate that the effective refrigerator can be observed without the feedback force $F_y$ if $T_x > T_y$. This result is consistent with the well-known behavior of the Brownian gyrator, which can exploit energy flows arising from the temperature difference between the two heat baths to operate in certain modes \cite{filliger2007}. However, the effective refrigerator requires $\Theta<1-b$ [Eq.~\eqref{eq:Qx}], so if $T_x<T_y$ a negative feedback coupling $b < 1 - \Theta <0$ is necessary (Class~2). This case fits the context of hair bundle models~\cite{Nadrowski2004,Barral2010,Barral2018}, which typically assume the temperature ratio $\Theta = 1.5$.

Although the original Brownian gyrator cannot exhibit limit-cycle behavior like nonlinear models of hair-bundle dynamics, it nevertheless generates its eponymous gyratory motion on average when $\Theta \ne 1$~\cite{filliger2007}. Moreover, by breaking the reciprocity of the harmonic coupling in our modified system, the feedback force can sustain gyration when $\Theta = 1$ \footnote{See an example in the \href{https://github.com/rbelousov/gyrodynamics/tree/main/examples/00-gyration}{interactive notebook}.}, stabilizing it against the destructive effects of fluctuations~\cite{Viot2024}. This motion can mimic spontaneous oscillations observed in biological systems or play its own role even in the presence of nonlinear interactions.

Thermodynamic patterns of energy conversion may arise in other biological contexts of periodic-signal processing, e.g., the circadian clock of a cyanobacterium \cite{nakajima2005,dong2008}, cilia \cite{gupta2026}, and flagella \cite{wan2016}. Conceptualizing these systems in terms of the modified Brownian gyrator may provide further insight into how they control energy flows to sense and respond to stimuli.

\begin{acknowledgments}
Y.T. acknowledges financial support from the Royal Thai Government Scholarship.

The authors also acknowledge the use of AI tools~\cite{chatgpt, claude, codex} for bibliographic search, as well as for language and coding assistance. All references were verified. The generated code was reviewed, manually refined, commented, and documented. The authors take full responsibility for the scientific content, interpretation, and conclusions of the manuscript.
\end{acknowledgments}

\section*{Data Availability Statement}
No experimental or simulated data were generated in this study. The analytical results were verified using numerical simulations with publicly available source code \footnote{Code and interactive examples supporting the findings of this paper are available at \url{https://github.com/rbelousov/gyrodynamics}.}.

\onecolumngrid
\newpage
\appendix
\crefalias{subsection}{appendix}
\section*{Appendices}

\subsection{\label{app:matrix}Matrix form of the modified Brownian gyrator}

The dynamics of the modified Brownian gyrator can be summarized concisely in matrix form by introducing a diagonal dissipative operator $\bm \Gamma = \diag(\gamma_x, \gamma_y)$, a symmetric stiffness $\bm H$, and a feedback coupling matrix $\bm B$:
$$
    \bm H = \begin{pmatrix}
        K_x & \rho \sqrt{K_x K_y} \\
        \rho \sqrt{K_x K_y} & K_y
    \end{pmatrix},\qquad
    \bm B = \begin{pmatrix}
        0 & 0 \\
        B_x & B_y
    \end{pmatrix}.
$$
Using these operators, we express the potential energy of the system $\bm z = (x, y)$ as
$$
    U = \frac{1}{2} \tra{\bm z} \bm H \bm z,
$$
and its motion by
\begin{equation}\label{eq:matrix}
    \dot{\bm z} = -\bm M \bm z + (2 \bm D)^{1/2} \bm \eta + \bm f,
\end{equation}
where we introduce the system matrix $\bm M = \bm \Gamma^{-1} (\bm H - \bm B)$, the force vector $\bm f = \tra{(A_x \sin(\omega_x t + \phi_x) / \gamma_x, 0)}$, and the diffusion tensor $$
    \bm D = \diag(D_x, D_y) = \diag(\kB T_x / \gamma_x, \kB T_y / \gamma_y).
$$
In components, the equations of motion then read
\begin{align}
    \label{eq:x_app}
    \dot{x} &= -M_{xx} x - M_{xy} y + a_x \sin(\omega_x t + \phi_x) + \sqrt{2D_x}\eta_x, \\
    \label{eq:y_app}
    \dot{y} &= -M_{yx} x - M_{yy} y + \sqrt{2D_y}\eta_y,
\end{align}
in which $a_x = A_x / \gamma_x$. Note that in the units introduced by \cref{eq:units} we have
\begin{align}
    D_x = \frac{\ell^2}{\mathcal T},\qquad
    D_y = \frac{\Theta}{r} D_x.
\end{align}

\subsection{\label{app:solution}Steady-state solutions of the modified Brownian gyrator}

The system of \cref{eq:x_app,eq:y_app} is equivalent to either of the following two second-order linear differential equations for $x(t)$ or $y(t)$, respectively:
\begin{align}
\label{eq:dxht} 
\ddot{x} + \lambda \dot{x} + \omega_0^2 x &= \psi_x(t) + \chi_x(t), \\
\label{eq:dyht} 
\ddot{y} + \lambda \dot{y} + \omega_0^2 y &= \psi_y(t) + \chi_y(t),
\end{align}
in which
\begin{align}
\label{eq:fxhd} 
\psi_x(t) &= M_{yy} a_x \sin(\omega_x t + \phi_x) + a_x \omega_x \cos(\omega_x t + \phi_x), \\
\label{eq:fxhnd} 
 \chi_x(t) &= M_{yy}\sqrt{2 D_x}\eta_x +\sqrt{2 D_x}\frac{d}{dt}\eta_x - M_{xy}\sqrt{2 D_y}\eta_y, \\
\label{eq:fyhd} 
 \psi_y(t) &= - M_{yx} a_x  \sin(\omega_x t + \phi_x), \\
\label{eq:fyhnd} 
 \chi_y(t) &= M_{xx}\sqrt{2 D_y}\eta_y + \sqrt{2 D_y}\frac{d}{dt}\eta_y  - M_{yx} \sqrt{2 D_x}\eta_x.
\end{align}

Because we are interested only in the steady-state solutions of $x(t)$ and $y(t)$, by adopting the method of Green's function
\begin{equation}\label{eq:g(t)} 
g(t) = \frac{e^{-\frac{t}{2}(\lambda-\sqrt{\lambda^2 - 4 \omega_0^2})} - e^{-\frac{t}{2} (\lambda+\sqrt{\lambda^2 - 4\omega_0^2})}}{\sqrt{\lambda^2 - 4\omega_0^2}},
\end{equation}
we ignore the transient correlation terms~\cite{Belousov2016} that vanish $t \to \infty$, and obtain
\begin{align}\label{eq:xss}
x_{\rm ss}(t) &= \int_{0}^{t} \psi_x(\tau)g(t-\tau)\, d\tau + \int_{0}^{t} \chi_x(\tau)g(t-\tau)\, d\tau,
\\\label{eq:yss}
y_{\rm ss}(t) &= \int_{0}^{t} \psi_y(\tau)g(t-\tau)\, d\tau + \int_{0}^{t} \chi_y(\tau)g(t-\tau)\, d\tau.
\end{align}

\subsection{Steady-state energy flows\label{app:energetics}}

To obtain the average energy flows, we choose to determine the heat flow $\avg{\dot{Q}_x}$ associated with the first particle from the first law Eq.~\eqref{eq:avgdU}. Therefore, we will explicitly derive $\avg{\dot{Q}_y}$, $\avg{\dot{W}_x}$, and $\avg{\dot{W}_y}$ in the following. For brevity, we denote the integrals
\begin{equation}
\Psi_x \equiv \int_{0}^{t} \psi_x(\tau)g(t-\tau)\, d\tau,\quad
\Xi_x \equiv \int_{0}^{t} \chi_x(\tau)g(t-\tau)\, d\tau,\quad
\Psi_y \equiv \int_{0}^{t} \psi_y(\tau)g(t-\tau)\, d\tau,\quad
\Xi_y \equiv \int_{0}^{t} \chi_y(\tau)g(t-\tau)\, d\tau,
\end{equation}
and thus the steady-state solution~\cref{eq:xss,eq:yss} become
$$
    x(t) = \Psi_x + \Xi_x, \qquad y(t) = \Psi_y + \Xi_y.
$$

From \cref{eq:dQy} we obtain
\begin{equation}
dQ_y = \big((K_y - B_y)y + (\gamma_x M_{xy}-B_x) x \big)\circ (- M_{yy} y - M_{yx} x + \sqrt{2 D_y}\eta_y)dt,
\end{equation}
By opening parentheses in the above expression, we then get
\begin{multline}
dQ_y = M_{yy}(B_y-K_y)(y \circ y \, dt) + M_{yx}(B_x-\gamma_x M_{xy})(x \circ x\, dt) + (M_{yx}(B_y-K_y)+M_{yy}(B_x-\gamma_x M_{xy}))(x \circ y \, dt) \\
+ \sqrt{2D_y}(K_y-B_y)(y \circ \eta_y\, dt) + \sqrt{2D_y}(\gamma_x M_{xy}-B_x)(x \circ \eta_y\, dt).    
\end{multline}
Finally, we can average the above expression over time by using \cref{eq:avg}.

The above procedure, applied to \cref{eq:dQy,eq:dWx,eq:dWy}, routinely yields the following expressions
\begin{align}
\label{eq:avgqy_dd}
\avg{\dot Q_y} &= M_{yy}(B_y-K_y)\avg{\dot{O}_1} + M_{yx}(B_x-\gamma_x M_{xy})\avg{\dot{O}_2} + \big(M_{yx}(B_y-K_y)+M_{yy}(B_x-\gamma_x M_{xy})\big)\avg{\dot{O}_3} \nonumber \\
&\quad + \sqrt{2 D_y}(K_y-B_y)\avg{\dot{O}_4} + \sqrt{2D_y}(\gamma_x M_{xy}-B_x)\avg{\dot{O}_5}, \\
\label{eq:avgwx_dd}
\avg{\dot W_x} &= -\gamma_x M_{xy} a_x \avg{\dot{O}_{6}} - \gamma_x M_{xx} a_x \avg{\dot{O}_{7}} + \gamma_x a_x^2 \avg{\dot{O}_{8}} + \gamma_x \sqrt{2 D_x} a_x \avg{\dot{O}_{9}}, \\
\label{eq:avgwy_dd}
\avg{\dot W_y} &= -M_{yy}B_y\avg{\dot{O}_1} - M_{yx}B_x\avg{\dot{O}_2} - (M_{yx}B_y+M_{yy}B_x)\avg{\dot{O}_3} + \sqrt{2D_y}B_y\avg{\dot{O}_4} \nonumber \\
&\quad  + \sqrt{2D_y}B_x\avg{\dot{O}_5},
\end{align}
where we introduced steady-state averages
\begin{align}
\label{eq:avgdO1}
\avg{\dot{O}_1} =  \avgss{y \circ y} =& \avgss{\Psi_y^2} + \avgss{\Xi_y \circ \Xi_y} + \avgss{\Psi_y \circ \Xi_y} + \avgss{\Xi_y \circ \Psi_y}
\nonumber\\
=& \frac{a_x^2 M_{yx}^2}{2\Upsilon} + \frac{D_y M_{xx}^2 + D_y \omega_0^2 + D_x M_{yx}^2}{\lambda \omega_0^2}, \\
\label{eq:avgdO2}
\avg{\dot{O}_2} = \avgss{x \circ x} =& \avgss{\Psi_x^2} + \avgss{\Xi_x \circ \Xi_x} + \avgss{\Psi_x \circ \Xi_x} + \avgss{\Xi_x \circ \Psi_x}
\nonumber\\
=& \frac{a_x^2 (M_{yy}^2 + \omega_x^2)}{2\Upsilon} + \frac{D_x M_{yy}^2 + D_x \omega_0^2 + D_y M_{xy}^2}{\lambda \omega_0^2},\\
\label{eq:avgdO3}
\avg{\dot{O}_3} =\avgss{x \circ y} =& \avgss{\Psi_x \Psi_y}  + \avgss{\Xi_x \circ \Xi_y} + \avgss{\Psi_x \circ \Xi_y} + \avgss{\Xi_x \circ \Psi_y}
\nonumber\\
=&  -\frac{a_x^2 M_{yx} M_{yy}}{2\Upsilon} -\frac{D_x M_{yx} M_{yy} + D_y M_{xx} M_{xy}}{\lambda \omega_0^2}, \\
\label{eq:avgdO4}
\avg{\dot{O}_4} = \avgss{y \circ \eta_y} =& \avgss{\Psi_y \circ \eta_y} + \avgss{\Xi_y\circ \eta_y} = \frac{\sqrt{2 D_y}}{2}, \\
\label{eq:avgdO5}
\avg{\dot{O}_5} = \avgss{x \circ \eta_y} =& \avgss{\Psi_x \circ \eta_y} + \avgss{\Xi_x\circ \eta_y} = 0, \\
\label{eq:avgdO6}
\avg{\dot{O}_{6}} = \avgss{\sin(\omega_x t + \phi_x)\circ y} =& \avgss{\Psi_y\sin(\omega_x t + \phi_x)} + \avgss{\sin(\omega_x t + \phi_x)\circ \Xi_y}
= \frac{a_x M_{yx}(\omega_x^2 - \omega_0^2)}{2 \Upsilon}, \\
\label{eq:avgdO7}
\avg{\dot{O}_{7}} = \avgss{\sin(\omega_x t + \phi_x)\circ x} =& \avgss{\Psi_x\sin(\omega_x t + \phi_x)} + \avgss{\sin(\omega_x t + \phi_x)\circ \Xi_x}
= \frac{a_x (M_{xx}\omega_x^2 + M_{yy} \omega_0^2)}{2\Upsilon}, \\
\label{eq:avgdO8}
\avg{\dot{O}_{8}} = \avgss{\sin^2(\omega_x t + \phi_x)} =& \frac{1}{2}, \\
\label{eq:avgdO9}
\avg{\dot{O}_{9}} = \avgss{\sin(\omega_x t + \phi_x) \circ\eta_x} =& 0,
\end{align}
which are evaluated by using standard rules of stochastic calculus. From \crefrange{eq:avgqy_dd}{eq:avgdO9} and the first law~\cref{eq:avgdU} we find the steady-state energy flows in \crefrange{eq:Qx}{eq:Wy}.

\subsection{\label{app:transitions}Changes of thermodynamic regimes in modified Brownian gyrator}
As discussed in \cref{sec:third}, each class of thermodynamic behavior of the modified Brownian gyrator allows the external driving to switch between only two regimes out of the total seven listed in \cref{tab:regimes}. In particular, this transition between two given regimes occurs in Classes 1--3 when just one of the four energy flows flips its sign. In Classes 4 and 5, two energy flows simultaneously change their signs. To derive the conditions for these transitions case by case, we seek nontrivial values of the signal parameters $(A_x > 0, \omega_x > 0)$ that make the relevant energy flows vanish. When this condition can be written as a function $A_x(\omega_x)$, we refer to it as a crossover line.

\paragraph*{Class 1.}---A nontrivial transition between the power transduction I and heater occurs when $A_x > 0$ and $\avg{\dot W_x} = 0$. From \cref{eq:Wx} we have $\avg{\dot{W}_x}<0$ for $\omega_x<\omega_c$, where
\begin{equation}\label{eq:class1}
   \omega_c = \sqrt{r^{-1}(b-1)M_{xy}^2-M_{yy}^2}.%\sqrt{\omega_0^2 - k_{xx}k_{yy}-k_{yy}^2},
\end{equation}
From this equation, it follows that the nontrivial transition occurs in Class 1 only for a restricted range of
\begin{equation}
b > 1 + \frac{r M_{yy}^2}{M_{xy}^2} > 1.%=1+\frac{(K_y-B_y)^2}{r\rho^2K_xK_y}.
\label{eq:bstar}
\end{equation}

\paragraph*{Classes 2 and 3.}---In these two classes we look for the amplitude $A_x$ that fulfills the condition $\avg{\dot Q_x} = 0$. From \cref{eq:Qx} we obtain in both cases
\begin{equation}\label{eq:class23}
    A_x(\omega_x) = \sqrt{\frac{2\gamma_x\Upsilon}{(M_{yy}^2 + \omega_x^2)\omega_x^2}\bp{\frac{\varepsilon M_{xy}^2(1-b-\Theta)}{r\lambda}}}.
\end{equation}

\paragraph*{Classes 4 and 5.}---Here we identify the amplitude $A_x$ that makes $\avg{\dot Q_y}$ and $\avg{\dot W_y}$ in \cref{eq:Qy,eq:Wy} vanish. In both classes, these conditions reduce to the same set of values:
\begin{equation}\label{eq:class45}
    A_x(\omega_x) = \sqrt{\frac{2\gamma_x \Upsilon}{\omega_x^2}\bp{\frac{\varepsilon(b+\Theta-1)}{(1-b)\lambda}}}.
\end{equation}

The conditions \cref{eq:class1,eq:class23} for the transitions between the thermodynamic regimes in Classes 1--3 also regard the changes of the operating modes defined in terms of the energy flows $\avg{\dot Q_x}$, $\avg{\dot W_x}$, and $\avg{\dot W_{\rm a}}$ (\cref{sec:fourth}). However, in Classes 4 and 5  we have to identify the crossover line $A_x(\omega_x)$ where $\avg{\dot W_{\rm a}} = 0$ from \cref{eq:Wa}, which coincides with \cref{eq:class45}.

\subsection{\label{app:regimes}A closer look at the thermodynamic regimes of the modified Brownian gyrator}

While the sign configuration of energy flows determines the thermodynamic regime (\cref{tab:regimes}) of the modified Brownian gyrator, it does not reflect the sense of natural thermal flow through the system, which may be an important physical characterization. While the second law of thermodynamics drives the heat flow from the hot to the cold reservoir, the parameter values $\Theta < 1-b$ or $\Theta > 1-b$ (for $b<1$) bias the respective terms to $\avg{\dot Q_x} > 0$ and $\avg{\dot Q_y} < 0$, or $\avg{\dot Q_x} < 0$ and $\avg{\dot Q_y} > 0$, respectively. However, these tendencies can be overridden by the external work.

The temperature drop between the two baths does not introduce interesting aspects of the heating and power-transduction regimes, because both heat flows are negative and the work term dominates over the second law. However, in the driven regimes I and II, and harvesting, we may distinguish the following scenarios.

\paragraph*{Driven regime I.}---While both power sources supply energy into the system ($\avg{\dot W_x} > 0$ and $\avg{\dot W_y} > 0$), they may eventually disrupt the natural flow of heat:
\begin{itemize}
    \item If $T_x > T_y$, heat is being pumped from the colder to the hotter bath against the temperature drop ($\avg{\dot Q_x}<0$, $\avg{\dot Q_y}>0$) by the power inputs. Then the system acts as a \textit{refrigerator}.
    \item If $T_x < T_y$, heat flows naturally in this regime. The system operates as a \textit{dissipator} of the injected mechanical energy.
    \item If $T_x = T_y$, the supplied power drives heat flow between two identical reservoirs. This regime corresponds to a \textit{heat shuttle}.
\end{itemize}

\paragraph*{Harvesting I.}---The feedback force harvests energy ($\avg{\dot W_y}<0$), a part of which comes from the external signal ($\avg{\dot W_x}>0$). Because this regime occurs only in Class 4, where $\Theta > 1-b> 1$, heat always flows from the hotter bath $y$ to the colder bath $x$. The system operates as a heat engine with an external power source when $\avg{\dot W_y} < - \avg{\dot W_x}$, and as a work-to-work transducer otherwise.

The same analysis applies to the driven and harvesting regimes II with the roles of the two baths exchanged. In particular, harvesting II occurs only in Class 3, where $T_x > T_y$.

\twocolumngrid
\bibliography{refs}% Produces the bibliography via BibTeX.

\end{document}